\documentclass[english, polish,11pt]{article}   
\usepackage[utf8]{inputenc}
\usepackage{lmodern}  %%%%%%%
\usepackage[T1]{fontenc}%%%%%% 
\usepackage{graphicx}				
\usepackage{cancel}
\usepackage{amsthm}
\usepackage{tikz}
\usepackage{pgfplots}
\usetikzlibrary{decorations.markings}
\usepackage{soul}
\usepackage{wrapfig} % in the preamble
\usepackage{comment}

\usepackage{xcolor}
\definecolor{mydarkgreen}{RGB}{0,100,0}			

\usepackage{hyperref}

\usepackage{amssymb}
\usepackage{amsmath}
\usepackage{amsfonts}
\usepackage{mathbbol}
\usepackage{accents}
\newcommand{\blue}{\color{blue}}
\newcommand{\red}{\color{red}}

\newlength{\dinwidth}
\newlength{\dinmargin}

\newif\ifshowdetails
\showdetailstrue
\hypersetup{
 linkcolor=blue,citecolor=blue, urlcolor=blue}

\newcounter{todo}

\newcommand{\reps}{{\color{red} \eps}}
\newcommand{\bleta}{{\blue \eta}}
\newcommand{\rephi}{ {\color{red} \vp} }
\newcommand{\mup}{P}
\newcommand{\todobox}[1]{
  \textcolor{blue}{
    \fbox{\parbox{0.9\textwidth}{#1}}%
  }
}

\newcommand{\mcW}{\mathcal{W}}
\newcommand{\todonotetag}{TODO\thetodo}
\newcommand{\todonote}[1]{%
\stepcounter{todo}%
{\let\thefootnote\todonotetag
\footnote{\todobox{#1}}%
}
}

\definecolor{detailsgray}{gray}{0.3}

\ifshowdetails
\newcommand{\detail}[1]{%
{\color{detailsgray}$\blacktriangleright${#1}$\blacktriangleleft$}%
}

\newcommand{\detailspar}[1]{
\par \noindent {\color{detailsgray} $\blacktriangleright$ \textit{#1} $\blacktriangleleft$ } \par
}

\newenvironment{details}{\par \noindent \begingroup\itshape\color{detailsgray} $\blacktriangleright$ \hrulefill%
\par \noindent \ignorespaces}{\par\noindent \hrulefill $\blacktriangleleft$  \endgroup \par \noindent}

\else
\newcommand{\detail}[1]{} 
\newcommand{\detailspar}[1]{} 
\usepackage{environ}
\NewEnviron{hide}{}

\fi

\newcommand{\free}{{\mrm{free}}}

\usepackage{tikz}
\usetikzlibrary{trees}
\usetikzlibrary{decorations.pathmorphing}
\usetikzlibrary{decorations.markings}

\newcommand{\mrm}{\mathrm}

\newcommand{\dd}{\mrm{d}}

\renewcommand{\mathbf}{\boldsymbol}

\newcommand{\mcR}{\mathcal R}
\newcommand{\mcF}{\mathcal F}

\newcommand{\mcL}{\mathcal L}

\newcommand{\mcA}{S}

\renewcommand{\i}{\mathrm i}

\newcommand{\ti}{\tilde}

\newcommand{\La}{\Lambda}

\newcommand{\be}{\beta}

\newcommand{\pa}{\partial}

\newcommand{\eps}{\varepsilon}
\newcommand{\de}{\delta}
\newcommand{\De}{\Delta}
\newcommand{\e}{\mathrm{e}}

\newcommand{\nin}{\noindent}
\newcommand{\si}{\sigma}
\newcommand{\ph}{\phantom}
\newcommand{\h}{\fr{1}{2}}

\newcommand{\om}{\omega}

\newcommand{\fr}[2]{\frac{#1}{#2}}

\newcommand{\real}{\mathbb{R}}

\newcommand{\la}{\lambda}
\newcommand{\non}{\nonumber}

\newcommand{\lan}{\langle}
\newcommand{\ran}{\rangle}

\newcommand{\vp}{\varphi}   %{\mathbf{v}_{\mathbf{P}}}

\def\proof{\noindent{\bf Proof. }}
\def\qed{$\Box$\medskip}
\newtheorem{theoreme}{Theorem } [section]

\newtheorem{proposition}[theoreme]{Proposition}
\newtheorem{lemma}[theoreme]{Lemma}
\newtheorem{definition}[theoreme]{Definition}
\newtheorem{corollary}[theoreme]{Corollary}
\newtheorem{remark}[theoreme]{Remark}
\newtheorem{example}[theoreme]{Example}
\newtheorem{criterion}[theoreme]{Criterion}
\newtheorem{conjecture}{Conjecture}
\newtheorem{assumption}{Assumption}

\newcommand{\bea}{\begin{assumption}}
	\newcommand{\eea}{\end{assumption}}
\newcommand{\beco}{\begin{conjecture} }
	\newcommand{\eeco}{\end{conjecture} }
\newcommand{\beq}{\begin{equation}}
	\newcommand{\eeq}{\end{equation}}
\newcommand{\beqa}{\begin{eqnarray}}
	\newcommand{\eeqa}{\end{eqnarray}}
\newcommand{\ben}{\begin{arabicenumerate}}
	\newcommand{\een}{\end{arabicenumerate}}
\newcommand{\bex}{\begin{example}}
	\newcommand{\eex}{\end{example}}
\newcommand{\ber}{\begin{remark}}
	\newcommand{\eer}{\end{remark}}
\newcommand{\bec}{\begin{corollary}}
	\newcommand{\eec}{\end{corollary}}
\newcommand{\bep}{\begin{proposition}}
	\newcommand{\eep}{\end{proposition}}
\newcommand{\becr}{\begin{criterion}}
	\newcommand{\eecr}{\end{criterion}}

\def\bel{\begin{lemma}}
	\def\eel{\end{lemma}}
\def\bet{\begin{theoreme}}
	\def\eet{\end{theoreme}}
\def\bed{\begin{definition}}
	\def\eed{\end{definition}}

\newcommand{\N}{\mathrm{N}}

\newcommand{\2}{\!\!&}

\newcommand{\bZ}{z}
\newcommand{\Cdot}{\,\cdot\,}

\title{Towards an understanding of the \emph{Yang-Mills Existence and Mass Gap} problem}
\author{Wojciech Dybalski\,$^a$, Alexander Stottmeister$^b$ \ and \
Yoh Tanimoto$^c$\,  \\[5mm]
\normalsize ${}^a$ Faculty of Mathematics and Computer Science, 
\normalsize Adam Mickiewicz University, \\
\normalsize ul.~Uniwersytetu Pozna\'nskiego 4, 61-614 Pozna\'n, Poland\\
\normalsize E-mail: {\tt wojciech.dybalski@amu.edu.pl} \\ [2mm]
\normalsize ${}^b$ Institut f\"ur Theoretische Physik, Leibniz Universit\"at Hannover, \\
\normalsize Appelstrasse 2, \ 30167 Hannover, Germany  \\ 
\normalsize E-mail: {\tt alexander.stottmeister@itp.uni-hannover.de} \\ [2mm] 
\normalsize ${}^c$ Dipartimento di Matematica, Universit\`a di Roma ``Tor Vergata''\\ 
\normalsize Via della Ricerca Scientifica, 1 - I--00133 Roma, Italy.\\ 
\normalsize E-mail: {\tt hoyt@mat.uniroma2.it} }

\date{}

\begin{document}

\maketitle

\vspace{0.3cm}

\begin{abstract}

Among the seven Millennium Prize Problems posed by the Clay Mathematics Institute, the Yang--Mills problem is arguably the least precisely formulated. A quarter-century after its announcement,
%no serious attempt has yet been made to formulate it with mathematical clarity.
it remains unclear what constitutes its solution.
This non-technical discussion should  
pave the way towards a mathematically sound and physically meaningful statement of the problem. We also comment on  proof strategies. This article continues our work  on the Bałaban approach to Wilsonian renormalization, initiated several years ago.

\end{abstract}

\section{Introduction}\label{introduction}

Quantum field theory (QFT) is the basis for our understanding of particle physics experiments.  Given the enormous resources invested in accelerator physics,  it is important to make 
sure that the underlying theory is logically consistent.  In this spirit  the Clay Mathematics Institute announced the famous Millennium Prize for a non-perturbative construction  of the Yang-Mills theory, one of the building blocks of the standard model of  particle physics.  
One would assume that any serious attempt to solve this problem would  start from formulating a conjecture and stating clearly the rules of the game. Surprisingly little is said about it in the official description of the problem \cite{JW06} or in the expository literature that followed \cite{Fa02, Wi08, MO18, Ch19, Do26}.  Even the 
recent candidate solution of the existence part of the problem, generated by AI, came with rather cryptic comments on the origin of the constructed quantum fields \cite{YMG26}.  
 The few concrete hints from \cite{JW06, YMG26} point to   the papers of Tadeusz Bałaban on the ultraviolet~(UV)  problem in Yang-Mills theory, such as \cite{Ba87}. These papers  are, however, very technical and do not address the broader conceptual picture. For  modern readers, even those familiar with mathematical foundations of QFT, it is not necessarily clear why Bałaban considers a certain sequence of effective actions on a lattice. More than that, it is not even a priori clear how these sequences are defined. In fact,  the pre-Wilsonian philosophy of `introducing counterterms so as to cancel UV divergencies'  obscures their definition and physical meaning.    Even expository discussions of the method, such as \cite{BJ85, GJ}, focus on particular steps in the construction and shy away from  the question of how these efforts should lead to  a QFT model in the continuum. Our overall impression is that a constructive definition  of a QFT, which would apply in principle to Yang-Mills theory in three or four dimensions, has never been clearly stated in the literature. This appears true even for a theory in a finite volume, suffering only from UV problems. The situation becomes much more obscure  when  hard infrared problems, like  mass generation, enter the game. 
We outline a possible formulation of the problem in this paper, attempting to extract the conceptual essence from  
a broad technical literature, with particular benefit from references \cite{Di13}, \cite[Section 4.2]{FFS92}. We stress the role of physically meaningful renormalization conditions in the infrared, as opposed to the philosophy of counterterms  cancelling UV divergencies.  Inspired by glueball physics \cite{MS82,  Ja15},  in Section~\ref{mass-gap} we suggest using trace anomaly matching to guide the formulation of renormalization conditions in theories with mass generation. As of today, the mass gap problem appears to have resisted all the human and AI efforts.
%\yoh{mention that recent AI slops do not prove mass gap?}

%%%%%%%%%%%%%%%%%%%%%%%%%%%%%%%%%%
\subsection{Origin of the ultraviolet problem: Faraday's extrapolation}\label{F-extrapolation}
%%%%%%%%%%%%%%%%%%%%%%%%%%%%%%%%%%

Let us go back to the 19th century when Michael Faraday introduced the concept of a field. He is also credited
with the Faraday law, which we state here in the differential form of Maxwell:
\beqa
\phantom{444}\mrm{rot}\, \vec{E}=-\fr{\pa \vec{B}}{\pa t}. \label{Faraday-law}
\eeqa
Let us now be very careful and ask  with which precision Faraday could  actually measure length in his experiments. It is difficult to say for sure but instrument readings on the scale of a few micrometres were understood and available around this date \cite[Section~300, pp.~222--224]{KL30}. Let us take as an illustrative value
\beqa
{ {\reps}}\simeq 10\mrm{\mu m}.
\eeqa
If so, then, arguably, the derivatives $\fr{\pa E_i(x)}{\pa x_j}$  occurring in (\ref{Faraday-law})  should actually be replaced with the difference quotients 
\beqa
 \fr{E_i(x+{\reps} e_j) -E_i(x)}{{\reps}}.
\eeqa
The extrapolation $\reps \to 0$ from difference quotients to derivatives was very natural back then in the 19th century, because nobody anticipated anything dramatic to happen at smaller scales. But today we know that at small scales the field  has quantum fluctuations which may undermine this continuum limit of Newton and Leibniz\footnote{Already the simple example of  Brownian motion demonstrates that fluctuations can lead to the loss of differentiability.}. If Faraday and Maxwell had known that quantum mechanics was coming, perhaps they would have defined the classical electromagnetic fields on a lattice, with a lattice spacing $\reps$, to leave room for quantum effects at smaller scales. But, for better or worse, they defined these fields in the continuum and this extrapolation to all scales was waiting to collide with quantum reality.
%%%%%%%%%%%%%%%%%%%%%%%%%%%%%%%%%%%%
\subsection{Faraday's extrapolation confronts quantum reality}\label{Faraday-extrapolation}
%%%%%%%%%%%%%%%%%%%%%%%%%%%%%%%%%%%%

One such famous collision happened after Dirac's  rules of canonical quantization were applied to  electrodynamics.   The resulting  commutation relations between the electromagnetic 
potential in Coulomb gauge and the electric field have the form
\beqa
\,[\hat{A}_{i}(t, \vec{x}), \hat{E}_{j}(t, \vec{y})]= \mrm{i} \hbar\, \de_{i,j}^{\bot}(\vec{x}-\vec{y}), \label{CCR}
\eeqa
where $\de_{i,j}^{\bot}$ is the transverse Dirac delta. In perturbation theory this led to a proliferation of integrals which were divergent at large energies, signaling wrong behaviour of the quantized theory at small scales. Although these divergences could be cleverly absorbed into the parameters of the model, which was recognized with a Nobel Prize awarded to  Feynman, Schwinger and Tomonaga,  not everybody was happy with such a solution.  Famously, Dirac was 
unhappy\footnote{See https://www.scientificamerican.com/blog/guest-blog/the-evolution-of-the-physicists-picture-of-nature.}. 
But also  pioneers of axiomatic QFT, such as A.S. Wightman, pointed out that quantum fields are operator valued distributions which do not make sense at a point due to quantum fluctuations \cite[pp. 100--101]{SW00}. So equal time commutation relations (\ref{CCR}) may be meaningless in the continuum. Fields require averaging over spacetime regions to  become meaningful operators.

%\newpage
%%%%%%%%%%%%%%%%%%%%%%%%%%%%%%%%%%%%%%
\subsection{Wilson and Bohr: reversing the extrapolation}\label{Bohr-correspondence}
%%%%%%%%%%%%%%%%%%%%%%%%%%%%%%%%%%%%%%
\begin{figure}[t]
    \centering
    \includegraphics[width=0.5\textwidth]{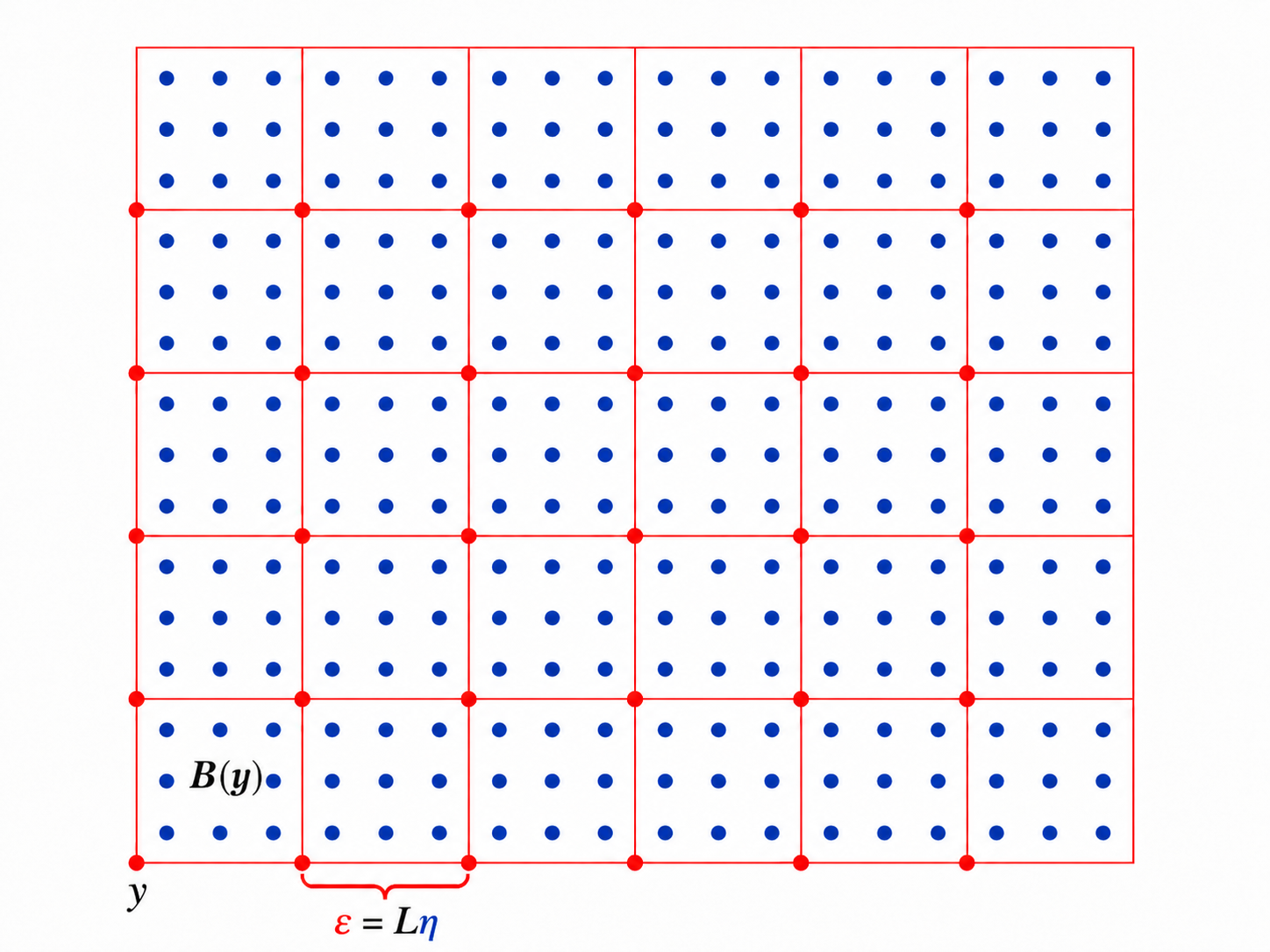}
\caption{Block averaging.}
    \label{fig:punkte2}
\end{figure}

 A constructive principle consistent with the insight that fields require spacetime averaging had to wait for Kadanoff and Wilson  and the idea of block averaging: Start from a microscopic theory on a very fine but finite lattice with spacing $0<\bleta<\reps$.  Quantize this theory by the usual methods (canonically or by path integrals) which is unproblematic on a finite lattice.  Then  average  the degrees of freedom over boxes of size given by Faraday's accuracy $\reps$ (cf. Fig~\ref{fig:punkte2}). By Bohr correspondence~\cite{BB25}, the resulting macroscopic theory must be consistent with the classical theory of Faraday and Maxwell.  After imposing this requirement,  known in this context as  `renormalization conditions',  take the limit $\bleta\to 0$. This is the correct continuum (or UV) 
limit as opposed to the Newton and Leibniz limit $\reps\to 0$ of Section~\ref{F-extrapolation}. Faraday's accuracy $\reps$ \textit{remains fixed}  and non-zero, say 10 $\mrm{\mu m}$ as suggested above  
\footnote{Cf. K.G. Wilson: ``We have already learned from all the problems and solutions of the renormalization problem that in the case of relativistic quantum field theory we are forced to take the continuum limit all over again. The solution of the continuum limit problem that was obtained by Newton and Leibniz is simply irrelevant to this particular problem.''   \cite[p.130]{Wi77}.}.

Thus a quantization  of a QFT model in the continuum is a combination of two procedures: usual quantization of finite subsystems on finer and finer $\bleta$-lattices followed by averaging of degrees of freedom and comparison of the result with a fixed  macroscopic theory on the $\reps$-lattice. As it appears obvious that macroscopic degrees of freedom emerge by some kind of coarse-graining from the microscopic ones, we prefer to think of this
averaging as a mechanism that connects the underlying quantum world and the perceived classical description,
%that really physically happens
as opposed to a technical trick, cf.\! \cite[p.~299]{Ha96}. This mechanism has to be accounted for in the mathematical description if quantum  fluctuations are sufficiently strong.  In this case the classical  actions  of the microscopic and macroscopic theories may be qualitatively very different.  Then  Bohr correspondence loses any connection  with canonical quantization and the microscopic classical action loses a direct physical 
meaning\footnote{In his discussion of  Bohr correspondence Haag writes: ``Looking at modern models developed in high energy physics such as quantum chromodynamics  it is true that they have the corresponding classical counterpart, namely the classical field theory with the same form of the Lagrangean. But this is not of much help for the translation between the description of experimental hardware and the mathematical symbols of the theory and it is questionable whether such a formal correspondence is a relevant aspect in a fully developed quantum theory" \cite[p.~302]{Ha96}. Thus Haag saw the  discrepancy between the empirical Bohr correspondence and canonical quantization as an argument against `classical crutches' in a mature quantum theory. We see this discrepancy as a consequence of coarse graining of degrees of freedom and interpret the microscopic classical action in the spirit of the scaling algebra approach \cite{BV95, Bu96}.\label{Haag-footnote}}.
For example, in the case of Yang--Mills theory the microscopic classical action describes massless gluons which escape detection at macroscopic scales due to color confinement.  Due to the presence of the dimensionful parameter $\reps$ this massless microscopic theory may coexist with a macroscopic theory of massive glueballs, which at first sight bears no resemblance whatsoever to the microscopic Yang-Mills theory.  We elaborate on this point in Section~\ref{mass-gap}.

We mention in passing that we refer here to the modern formulation of  Bohr correspondence  due to Bohm~\cite[p.~31]{Bo51} which says that in the classical limit, where many quanta are involved, the quantum laws lead to the classical equations as an average. For a comprehensive discussion of this concept we refer to \cite{BB25}.

%%%%%%%%%%%%%%%%%%%%%%%%%
\section{How to quantize fields?}\label{How-to-quantize}
%%%%%%%%%%%%%%%%%%%%%%%%%
\setcounter{equation}{0}

%%%%%%%%%%%%%%%%%%%%%%%%%%%%%%%%%%
\subsection{Euclidean path integral quantization}\label{Euclidean-path}
%%%%%%%%%%%%%%%%%%%%%%%%%%%%%%%%%%

\begin{figure}[t]
    \centering

    \begin{minipage}[t]{0.45\textwidth}
        \centering
        \includegraphics[width=0.7\linewidth]{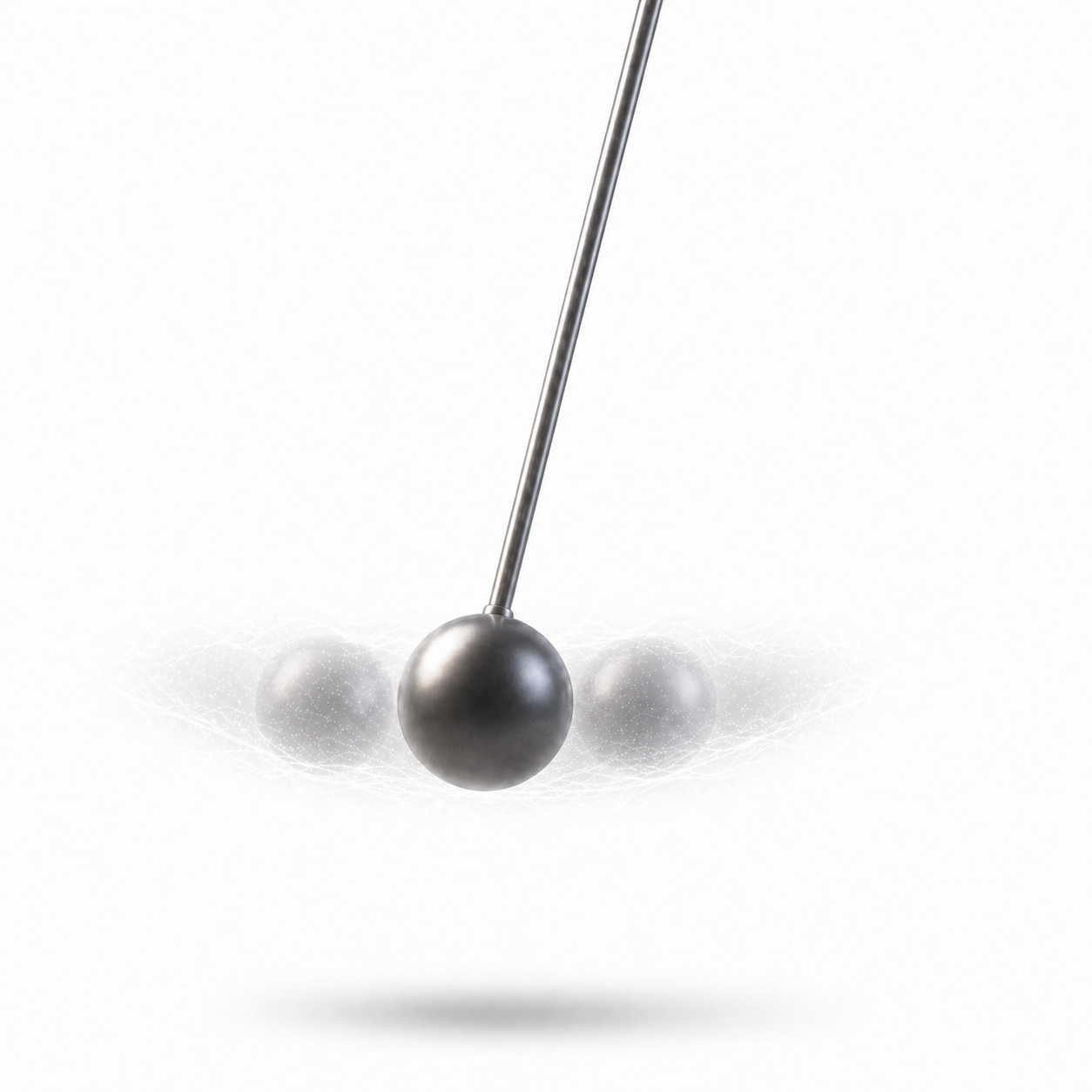}
        \caption{Fuzzy pendulum.}
        \label{fig:pendulum}
    \end{minipage}
    \hfill
    \begin{minipage}[t]{0.45\textwidth}
        \centering
        \raisebox{1cm}[0pt][0pt]{%
            \includegraphics[width=0.7\linewidth]{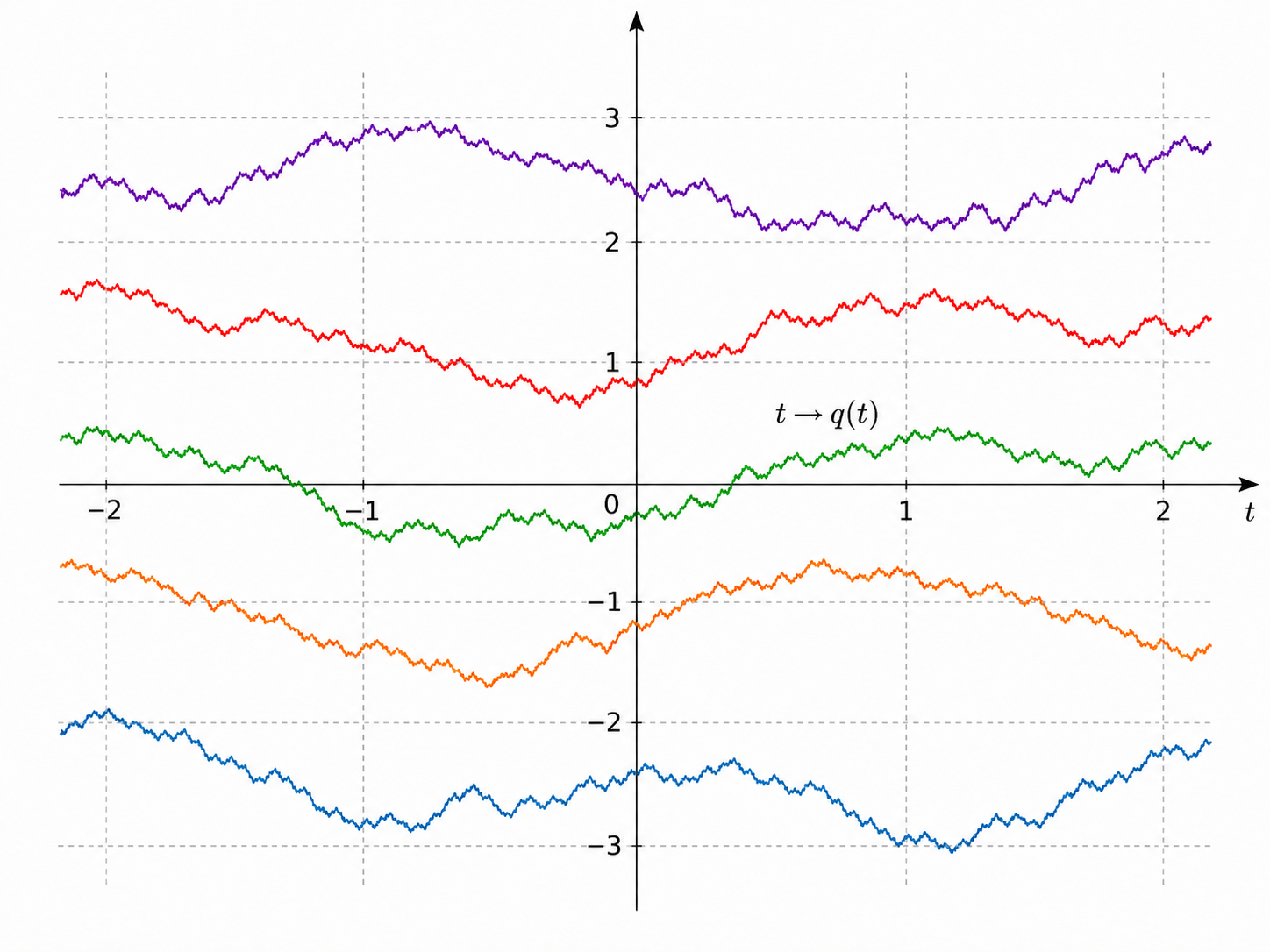}%
        }
        \vphantom{\includegraphics[width=0.7\linewidth]{curves.png}}        
               
        \caption{Ensemble of paths.}
        \label{fig:paths}
    \end{minipage}

\end{figure}

Let us recall the passage from canonical quantization to the Euclidean path integral quantization in the simple case of the harmonic oscillator. We start from the usual Hamiltonian:
\beqa
\hat{H}=\fr{\hat{p}^2}{2m}+\fr{m\om^2 \hat{q}^2}{2}, \textrm{ where }  [\hat{q},  \hat{p}] 
=\i \hbar.
\eeqa  
A picture which a physicist may have in mind  when looking at these formulas is that of a fuzzy pendulum, cf. Fig~\ref{fig:pendulum}. 
But there is also a  different picture available for the same system: The vacuum (the lowest energy state) expectation values of products of position operators translated in imaginary time can be computed as expectations of a certain statistical physics system:
\beqa
\lan 0| \hat{q}(\i t_1)\ldots  \hat{q}(\i t_n)|0\ran
=\int q(t_1)\ldots q(t_n) \dd P(q),  \textrm{ where } \dd P(q):=\fr{1}{Z} \e^{-\fr{1}{\hbar}S^{\mrm{cl}}(q)}\dd q.  \label{HO-measure}
\eeqa
 It is given by a Boltzmann probability distribution on an ensemble of paths with the Euclidean action:
 \beqa
 S^{\mrm{cl}}[q]:=\int  \bigg(\fr{m \dot{q}(t)^2 }{2}+ \fr{m\om^2  q(t)^2}{2}     \bigg)dt. 
  \eeqa
So from a quantum mechanical system we passed to an auxiliary system in thermal equilibrium. Or, from a fuzzy pendulum  to a fluctuating ensemble of paths, cf. Fig~\ref{fig:paths}. The procedure of quantization in the Euclidean path integral setting consists in the second formula in (\ref{HO-measure}): the classical action $S^{\mrm{cl}}$ gives rise to the measure $\dd P$ which encodes quantum fluctuations. In the semi-classical regime  $\hbar\to 0$ these fluctuations are small and the measure is concentrated near minima of the action, which are the Euclidean classical configurations.

%%%%%%%%%%%%%%%%%%%%%%%%%%%%%%%%%%%%%%%%%%%%%%%%%%%%
\begin{figure}[t]
    \centering

    \begin{minipage}[t]{0.45\textwidth}
        \centering
        \includegraphics[width=0.7\linewidth]{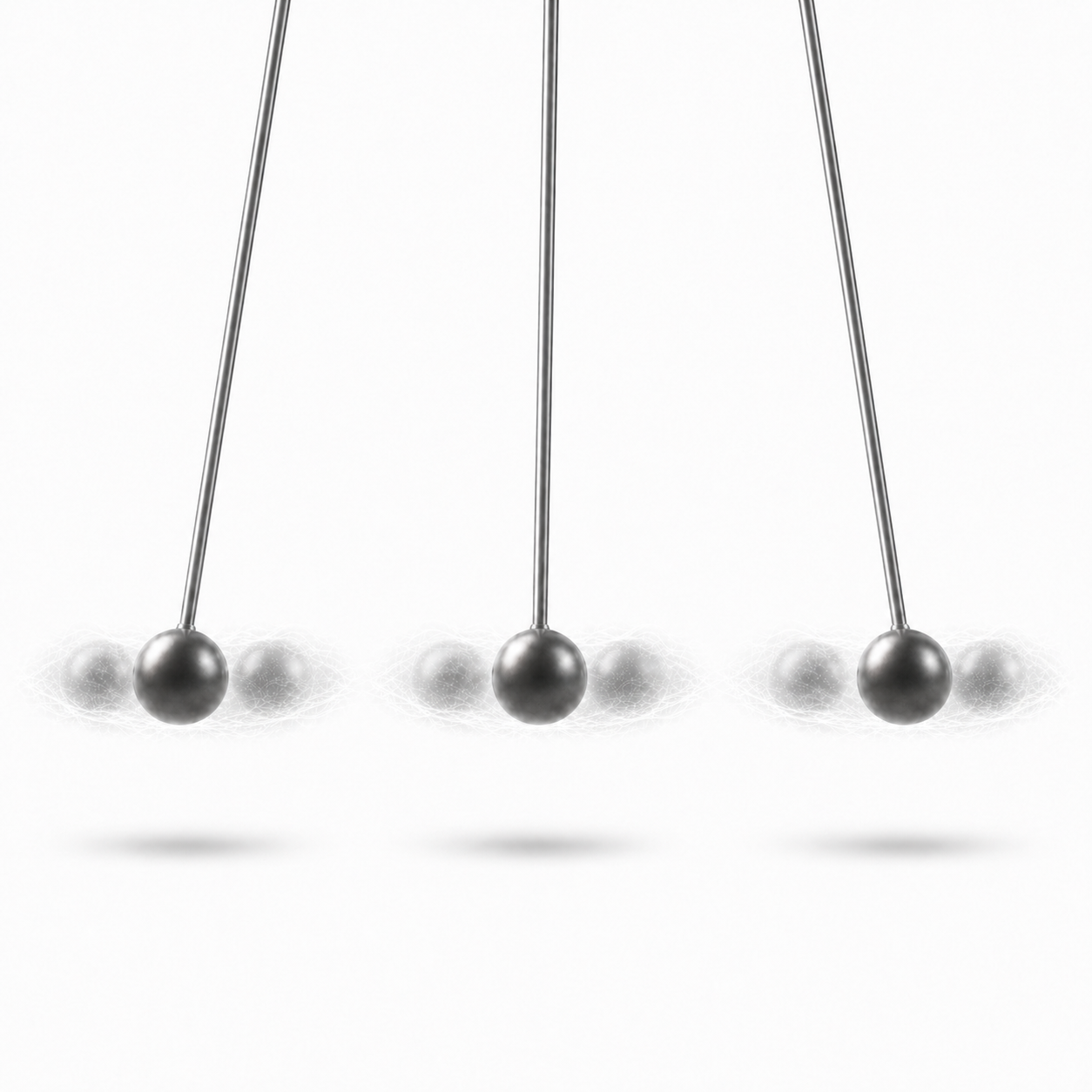}
        \caption{Fuzzy pendula.}
        \label{fig:pendula}
    \end{minipage}
    \hfill
    \begin{minipage}[t]{0.45\textwidth}
        \centering
        \raisebox{1cm}[0pt][0pt]{%
            \includegraphics[width=0.7\linewidth]{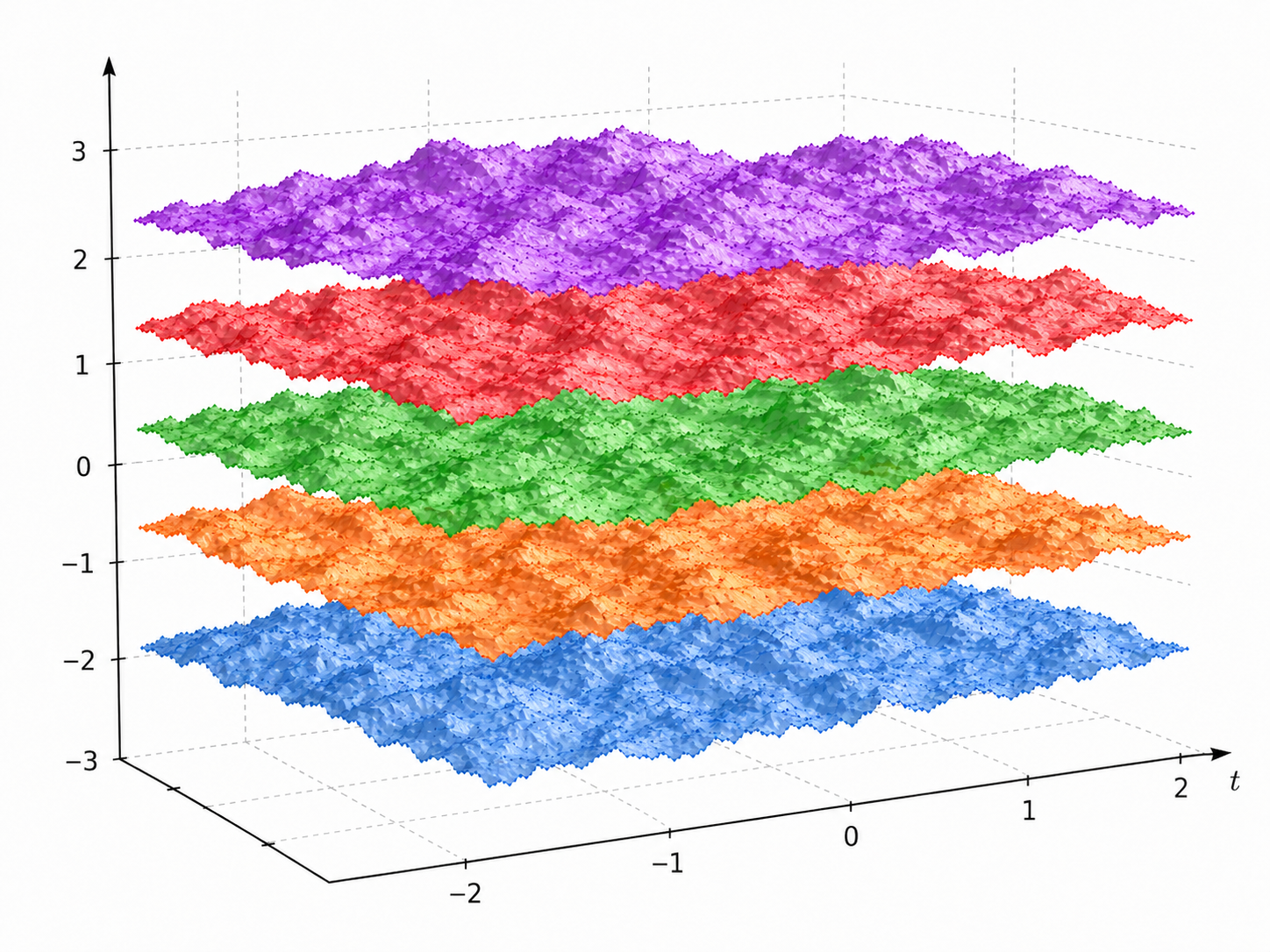}%
        }
        \vphantom{\includegraphics[width=0.7\linewidth]{surfaces.png}}        
        \caption{Ensemble of field configurations.}
        \label{fig:surfaces}
    \end{minipage}

\end{figure}

Now the first conceptual step towards quantum field theory is easy to visualize: One can think about quantum field theory as  a collection of harmonic oscillators, one at each point of space, see Fig.~\ref{fig:pendula}.  Then, accordingly, for each point of space we have an ensemble of paths as in Fig.~\ref{fig:surfaces}. In other words, we have a statistical ensemble of surfaces which are field configurations on Euclidean spacetime. As these surfaces may be very rough, it is reasonable to consider them on a lattice and carefully let $\bleta\to 0$ as described above. 

%%%%%%%%%%%%%%%%%%%%%%%%%%%%%%%%
\subsection{Field configurations and action}
\label{Field-configurations-action}
%%%%%%%%%%%%%%%%%%%%%%%%%%%%%%%%
\newcommand{\blphi}{{\blue \phi}}
\newcommand{\clbl}{{\blue\mrm{cl}}}
\newcommand{\CL}{{\red \mrm{\scriptscriptstyle{CL}}} }
 \newcommand{\mcQ}{\mathcal{Q}}
 \newcommand{\eff}{{\red \mrm{\scriptscriptstyle{EFF}}}}
 \newcommand{\cl}{{\red \mrm{cl}  } }

\begin{figure}[t]
    \centering
    \includegraphics[width=0.40\textwidth]{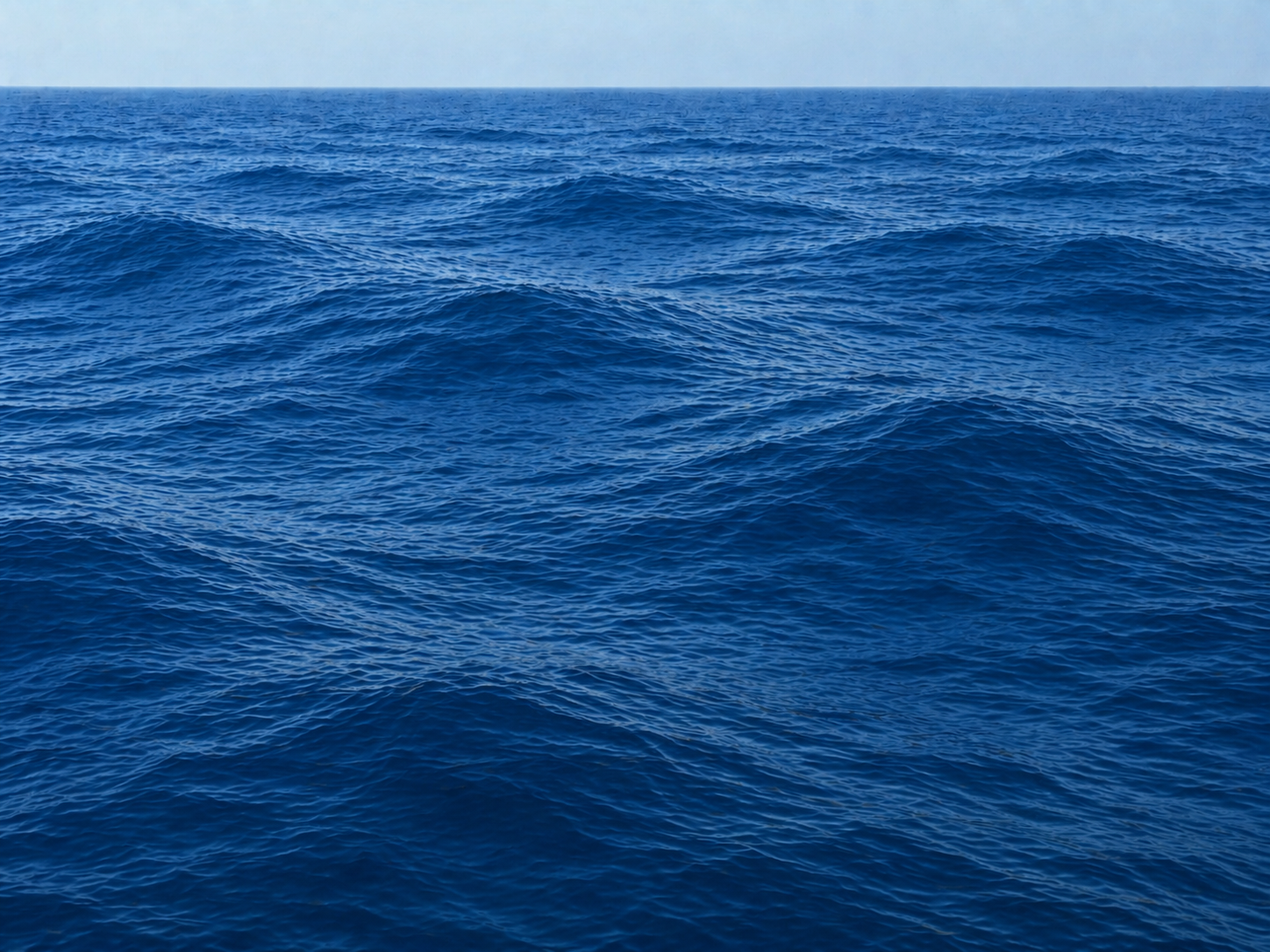}
\caption{Waves on water as an analogy of field configurations.}
    \label{fig:waves}
\end{figure}

Guided by the above considerations, we will now start with a construction of a Euclidean quantum field theory on a lattice of spacing $\bleta$. For this purpose, it is helpful to imagine a typical field configuration (i.e., one of the surfaces in Fig.~\ref{fig:surfaces})  as waves on water from Fig~\ref{fig:waves}. First, we introduce  the macroscopic classical action $S_{\bleta}^{\CL}$ which describes  the behaviour of  big  waves. In the standard example of   $\phi^4$ theory in three
spacetime dimensions\footnote{We take three  dimensions here due to the trivialization problem of $\phi^4$ in four dimensions \cite{AD21}. Given this triviality problem of scalar fields,  Yang-Mills theory appears to be the simplest candidate for a non-trivial theory on physical spacetime.} it has the form
\beqa
S_{\bleta}^{\CL}\2=\2\mcA^{\CL}_{\bleta, \mrm{free}}+V^{\CL}_{\bleta}, \\
\mcA^{\CL}_{\bleta, \mrm{free}}\2=\2 \bleta^3\sum_{x\in \La_{\bleta}}  \fr{1}{2}\blphi(x)\, (-\De_{\bleta}+m^2) \,\blphi(x),\label{quadratic-part}\\
V^{\CL}_{\bleta}\2=\2 \bleta^3\sum_{x\in \La_{\bleta}} \fr{\la}{4!} \blphi(x)^4,
\eeqa
where $\La_{\bleta}$ is the $\bleta$-lattice of Fig.~\ref{fig:punkte2}, with periodic boundary conditions and $\De_{\bleta}$ is the lattice Laplacian.
 The quadratic part~(\ref{quadratic-part}) resembles the sum of harmonic oscillator energies over all points of spacetime from Subsection~\ref{Euclidean-path}.   This action is `classical' in the sense that the action with the same coefficients on the $\reps$-lattice would describe what experimentalists actually measure. We define it on the $\bleta$-lattice, rather than on the $\reps$-lattice, to facilitate its comparison with the effective action in   (\ref{callibration}) below.
 The coefficients of $S_{\bleta}^{\CL}$ are \emph{known} and independent of $\bleta$ so it has an obvious  continuum limit as $\bleta\to 0$. It will enter the quantization procedure indirectly,
 via Bohr correspondence, as will be explained in Subsections~\ref{Renormalization-conditions}, \ref{How-to-quantize-fields} below.   
 
Let us now try to capture also the behaviour of small ripples in Fig~\ref{fig:waves}, occurring at fine scales $\bleta$. 
For this purpose,  
 we introduce a different action, which we call   the microscopic classical action  $\mcA^{\clbl}_{\bleta}$.  In principle it has to be guessed. 
  In the case of  $\phi^4$ theory, it can be  obtained  from $S_{\bleta}^{\CL}$ by a somewhat peculiar reshuffling of terms  between the free action  and the interaction, and making some coefficients $\bleta$-dependent: 
  \beqa
  \mcA^{\clbl}_{\bleta}\2=\2\mcA^{\clbl}_{\bleta, \mrm{free}}+V^{\clbl}_{\bleta}, \label{splitting}\\
  \mcA^{\clbl}_{\bleta, \mrm{free}}(\blphi)\2:=\2
 \bleta^3\sum_{x\in \La_{\bleta}}  \fr{1}{2}\blphi(x)\, (-\De_{\bleta}+m^2) \,\blphi(x), \label{quadratic-part-one} \\  
  V^{\clbl}_{\bleta}(\blphi)\2:=\2\bleta^3 \sum_{x\in \La_{\bleta}}  \big\{c_{\bleta}+\h \mu_{\bleta}\,\blphi(x)^2+ 
  \fr{\la_{\bleta}}{4!}\, \blphi(x)^4 \big\}.  \label{interaction-part}
 \eeqa
 In the pre-Wilsonian jargon the difference $\mcA^{\clbl}_{\bleta}- S_{\bleta}^{\CL}$ is known under the uninspiring name of `counterterms'. Their presence and $\bleta$-dependence  were originally motivated by the need of cancelling the UV divergencies mentioned in Subsection~\ref{Faraday-extrapolation}. We prefer to think about this difference as a real physical effect -- change of the effective laws at the scale $\bleta$ caused by the presence of fluctuations\footnote{The ripples are `microscopic classical'  fluctuations, understood as roughness of an individual surface minimizing $S_{\bleta}^{\clbl}$. We reserve the term `quantum fluctuations' for differences between distinct surfaces in the ensemble.}, visualized as ripples in  Fig~\ref{fig:waves}. The  $\bleta$-dependence of the parameters is enforced by  Bohr correspondence, which relates $\mcA^{\clbl}_{\bleta} $  to $S_{\bleta}^{\CL}$. 
% \st{and not the need to sweep some infinities under %the rug.}

  We note in  passing that this dependence may prevent a naive continuum limit of $V^{\clbl}_{\bleta}$.   
  At the present stage of the discussion the coefficients of $S_{\bleta}^{\clbl}$ are \emph{unknown} as we have not imposed Bohr correspondence yet.  
 It is a candidate theory which we keep just concrete enough to be able to perform
 the path integral quantization $\mcA^{\clbl}_{\bleta} \to \e^{-\fr{1}{\hbar} \mcA^{\clbl}_{\bleta}( \blphi)  }\dd \blphi$ (cf. Subsections~\ref{Euclidean-path} and~\ref{measures}). The action 
 $\mcA^{\clbl}_{\bleta}$ is `classical' in the sense that it is the input for this path integral quantization.

The above procedure of inspired guessing of the microscopic action from the macroscopic one is by no means general. The process of guessing classical actions of gauge theories has a long and convoluted history which is probably far from complete.  By a lucky guess, $\mcA^{\CL}_{\bleta}$ of electrodynamics, which we owe to Faraday and Maxwell, inspired the form of the microscopic classical action 
$\mcA^{\clbl}_{\bleta}$ for Yang-Mills theories. This action  is the familiar non-abelian gauge theory describing massless gluons. However, the macroscopic classical action $\mcA^{\CL}_{\bleta}$ for Yang-Mills  is a theory of massive glueballs  which is only  partially understood (cf. Section~\ref{mass-gap}). The fact that 
$\mcA^{\clbl}_{\bleta}$ and $\mcA^{\CL}_{\bleta}$ are dramatically different for Yang-Mills theories is the central difficulty of the  Millennium Prize Problem. Standard textbooks do not really teach us how to quantize in this situation; it is part of the problem to figure it out!

%%%%%%%%%%%%%%%%%%%%%%%%%%%%%%%%%%%%%%
%%%%%%%%%%%%%%%%%%%%%%%%%%%%%%%%%%%%%%

%%%%%%%%%%%%%%%%%%%%%%%%%%%%%%%%%%%%%%%% 
\subsection{Measures and partition function}\label{measures}
%%%%%%%%%%%%%%%%%%%%%%%%%%%%%%%%%%%%%%%%
\newcommand{\hbarr}{\fr{1}{\hbar}} 
 
In this subsection we will not need the concrete formulas for the classical actions of  $\phi^4$-theory
but we will rely heavily on the decomposition $\mcA^{\clbl}_{\bleta}=\mcA^{\clbl}_{\bleta, \mrm{free}}+V^{\clbl}_{\bleta}$, which appeared in (\ref{splitting}). This assumption, which is too restrictive for gauge theories,  will be removed in 
Subsection~\ref{gauge-fields-section}.

Like in the example of the harmonic oscillator, cf.  formula~(\ref{HO-measure}) above,   we introduce the free measure as a probability measure of the following form: 
 \beqa
 \dd P_{\bleta,\free}(\blphi):=\fr{1}{Z_{\bleta,\mrm{free}}}\e^{-\hbarr \mcA^{\clbl}_{\bleta, \mrm{free}}(\blphi)  } \dd \blphi,
 \eeqa
 where $\dd \blphi:=\prod_{x\in \La_{\bleta}}d\blphi(x)$. Now we perturb this measure by the interaction as follows:
 \beqa
 \dd P_{\bleta}(\blphi):=\e^{-\hbarr V^{\clbl}_{\bleta}(\blphi)} \dd P_{\bleta,\free}(\blphi).
  \label{int-measure}
 \eeqa
This interacting measure is not a probability measure for non-zero $V_{\bleta}^{\clbl}$. Its normalization constant
\beqa
Z_{\bleta}:=\int \e^{-\hbarr V^{\clbl}_{\bleta}(\blphi)} \dd P_{\bleta,\free}(\blphi)
\eeqa 
is called the partition function. 

In the Bałaban approach the first step in the construction of a QFT is to control the continuum limit 
of the partition function. After this is achieved, one tries to control other quantities of interest, such as correlation
functions. Then, one tries to take the infinite volume limit, verify suitable axioms, which allow for going back from imaginary
time to real time (cf. (\ref{HO-measure}) and \cite[Section~6]{GJ})  and also ensure that the resulting model differs from  free field theory. But we focus in this note on the first step which is the continuum limit of the partition function.

 If we tried to prove the existence of  $\lim_{\bleta\to 0}Z_{\bleta}$ at this stage, we 
would encounter the following problem, alluded to in Subsection~\ref{Field-configurations-action}: we do not know the parameters hidden in $V^{\clbl}_{\bleta}$, specifically we do not know their dependence on $\bleta$ so the question is ill--posed.  To even define the sequence $\{ Z_{\bleta} \}_{0<\bleta\leq  \reps }$, not to speak of proving its convergence, 
we have to fit our theory to data at macroscopic scales and ensure  it has a correct semi-classical limit. These steps,  which we collectively refer to as Bohr correspondence,  will be the subject of the remainder of this section.

To connect to our earlier elaborations,  the famous UV divergences in QFT, mentioned in Subsection~\ref{Faraday-extrapolation}, emerged from attempts to compute the continuum limit of $Z_{\bleta}$ (and other relevant quantities) \`a la Newton and Leibniz. That is, while keeping  the parameters  of $V^{\clbl}_{\bleta}$ independent of $\bleta$.   In the light of our discussion from  Subsection~\ref{Bohr-correspondence},  such a choice may not lead to a correct semi-classical  limit of the theory. As stressed in Subsection~\ref{Field-configurations-action}, the $\bleta$-dependence of the parameters is not enforced by the necessity to cancel UV divergencies. Instead, it is enforced by Bohr correspondence. If the latter principle is respected, no UV divergencies should occur.  
 
 %%%%%%%%%%%%%%%%%%%%%%%%%
 \subsection{Block averaging}\label{block-averaging-section}
 %%%%%%%%%%%%%%%%%%%%%%%%%

\begin{figure}[!t]
\centering
\begin{minipage}{0.42\textwidth}

\centering
\begin{tikzpicture}
\coordinate (X) at (0,0);
\node (Y) at (2,2) {\Large $\real^n$};

\draw[->, thick]
  (X) .. controls (0.5,1.4) .. 
node[midway, rotate=0] {Functionals}
  (Y);
\end{tikzpicture}

\vspace{-0.8cm}

\includegraphics[width=1.0\textwidth]{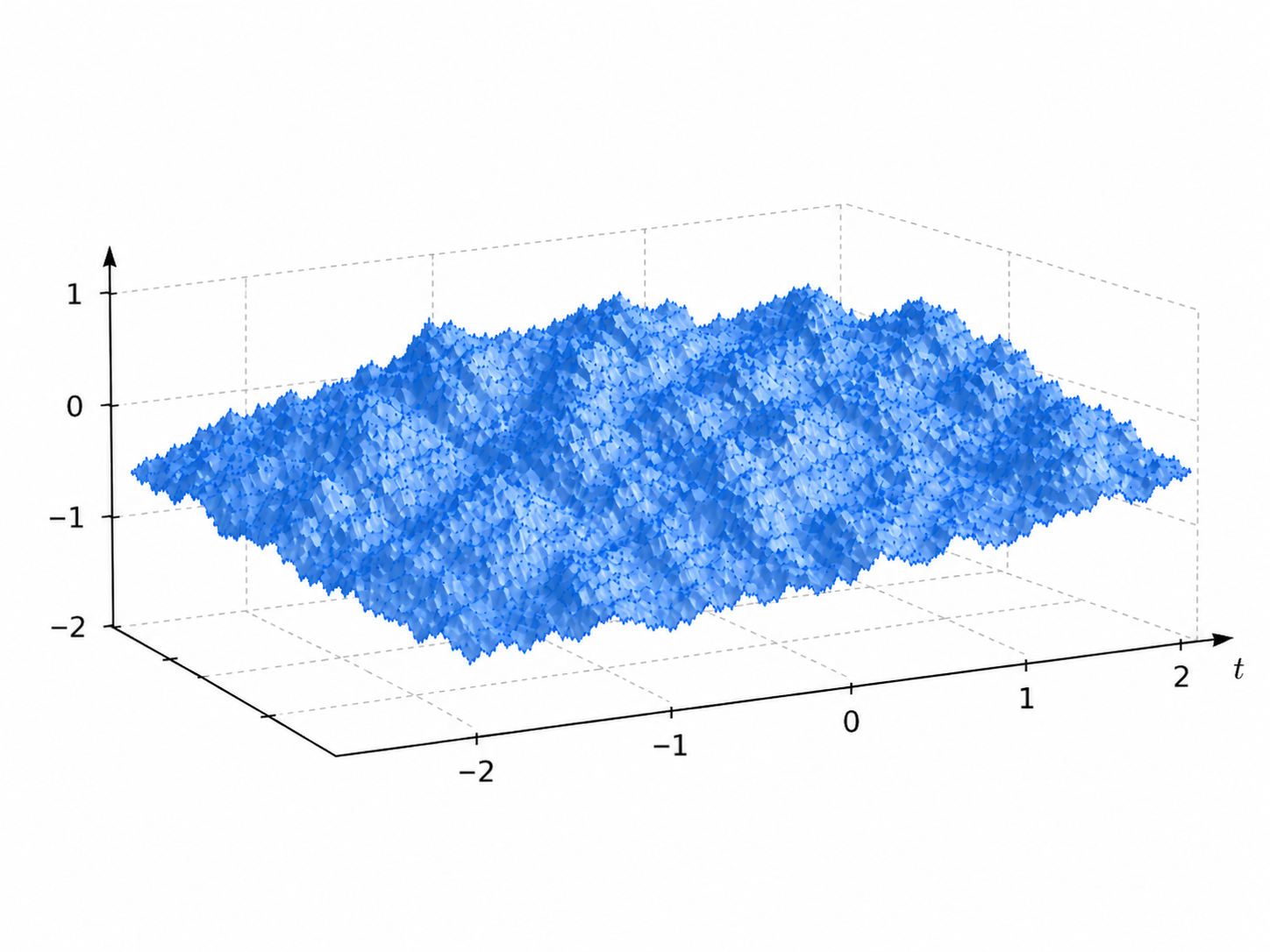}

\end{minipage}
\hfill
%%%%%%%%%%%%%%
\begin{minipage}{0.10\textwidth}
\centering
%\visible<1->{
\vspace{-0.8cm}
\Large $\overset{\mcQ}{\longrightarrow}$\\
\vspace{2cm}
\Large $\overset{Q}{\longrightarrow}$
%}
\end{minipage}
\hfill
%%%%%%%%%%%%%%
\begin{minipage}{0.42\textwidth}

\vspace{0.5cm}

\centering
\begin{tikzpicture}
\coordinate (X) at (0,0);
\node (Y) at (2,2) {\Large $\real^n$};

\draw[->, thick]
  (X) .. controls (0.5,1.4) .. 
node[midway, rotate=0] {Macroscopic functionals}
  (Y);
\end{tikzpicture}

\vspace{-0.8cm}

\includegraphics[width=1.0\textwidth]{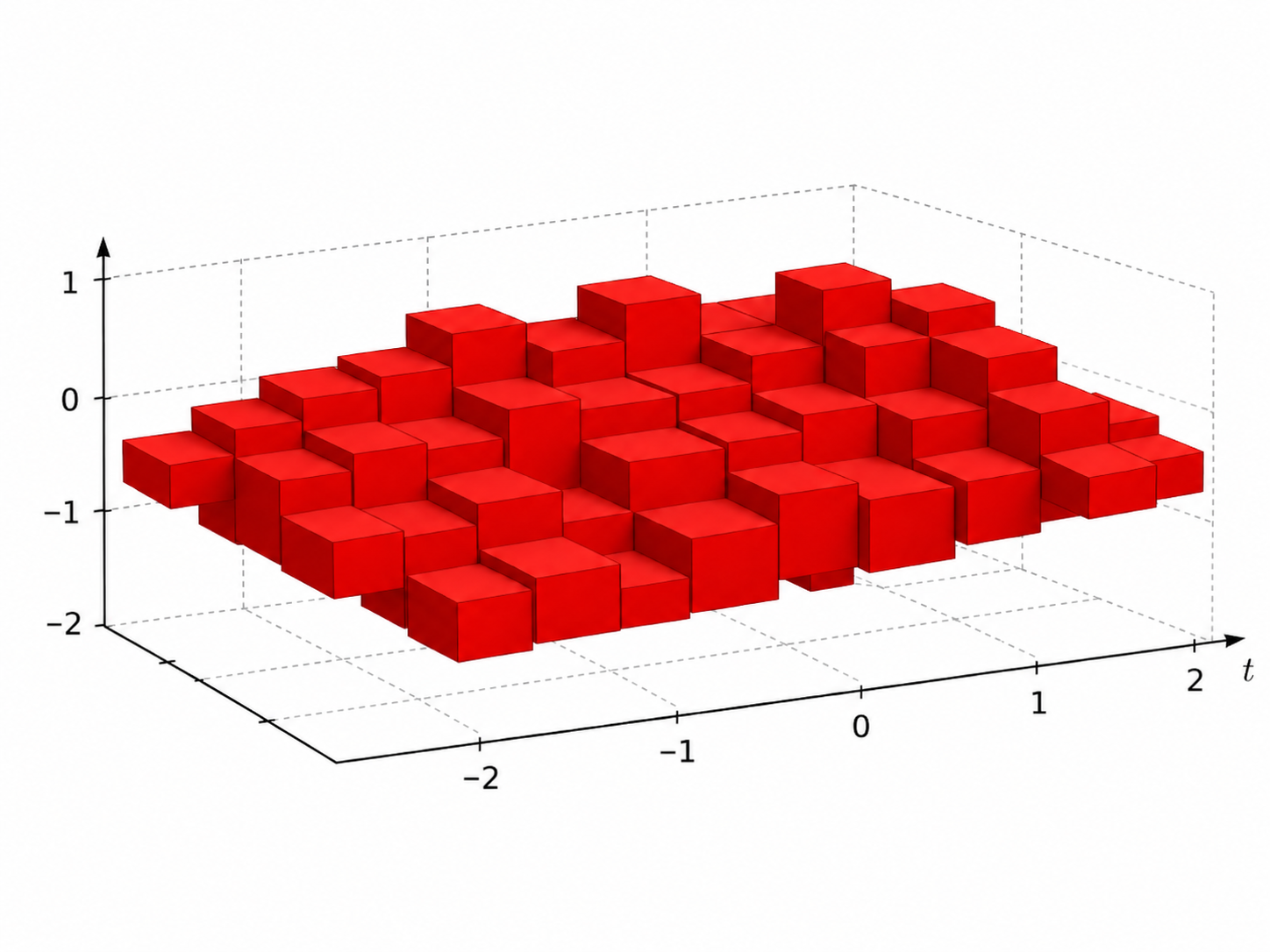}
\end{minipage}
\caption{Block averaging $Q$ and its lifting $\mcQ$ to functionals on field configurations.}
\label{fig:block-averaging}
\end{figure}

A tool to implement the Bohr correspondence   is the block averaging  operation:
\beqa
 (Q\, \blphi)(y):=\fr{1}{L^d} \sum_{x\in B(y)} \blphi(x). \label{Q-def}
\eeqa
 It averages the field over blocks $B(y)$ of size $\reps$ indicated in Fig. \ref{fig:punkte2}.  To obtain the value of the new field at point $y$ of the red lattice we simply take the arithmetic average of values at the blue points inside the box. 
In other words, the block averaging $Q$ approximates microscopic field configurations by  macroscopic configurations,  which have no structure on scales below the Faraday accuracy $\reps$. They are simply step functions on boxes of size $\reps$, see Fig. \ref{fig:block-averaging}.

Now measurements on the field are described by functionals from field  configurations to, say, $\real^n$. Interestingly, our $Q$ can be lifted to a projection, denoted $\mcQ$,  which maps these functionals onto the subspace of macroscopic functionals. The macroscopic functionals are  insensitive to the microscopic structure of the configurations and correspond to measurements with macroscopic devices. Mathematically, this projection is the conditional expectation under the free measure, given the random variable~$Q$: 
\beqa
\mcQ(\,\cdot\,):=\mathbb{E}_{P_{\bleta,\free}}[\,\,\cdot\,\,|\,Q\,]. \label{cond-one}
\eeqa
In other words, $\mathcal{Q}F$ is the best estimator of $F$ by macroscopic measurements.  The simplest $F$ we can choose is the identity. In this case we obtain the best estimator of the field itself by macroscopic measurements:
\beqa
\blphi^0(Q\,\cdot\,):=(\mcQ\, \mrm{identity})(\,\cdot\,). \label{cond-two}
\eeqa
For reasons which will become clearer in the following,  we will refer to $\blphi^0$ as the background field.

Let us now  project something more complicated, namely the exponential function of the microscopic potential.
We obtain the exponential function of the effective potential, which turns out to be   a function of the best estimator of the field (cf. \cite[Section 1]{DST26}): 
\beqa
\e^{-\hbarr V^{\eff}_{\bleta}(\blphi^0(Q\,\cdot\,)  ) }:=( \mcQ \e^{- \hbarr V^{\clbl}_{\bleta}})(\,\cdot\,). 
\label{cond-three}
\eeqa

We remark that this conditional-expectation structure of block averaging is already implicit in the formulation of Gawędzki and Kupiainen \cite{GK80}.
%We elaborate on the connection with the usual formalism in \cite[Section 1]{DST26}. 
 It is easy to restate this in a more familiar way, cf. \cite[Section 1]{DST26}
%\footnote{In practice, we do not scale from $\bleta$ to $\reps$ in one step, but do it recursively in small steps, in order to %keep the large field contributions under control.}:}
%But we mention already here, for future reference, the following, more concrete characterization of the effective action 
\beqa
\e^{-\hbarr V^{\eff}_{\bleta}(\blphi^0(\rephi))}=
\fr{\mcR\big( \e^{-\hbarr S^{\clbl}_{\bleta}(\Cdot)}  \big)(\rephi) }{\mcR\big(  \e^{-\hbarr S^{\clbl}_{\bleta,\free}(\Cdot)}   \big)(\rephi)  },\quad \mcR(F)(\rephi):=\int F(\blphi)\de(\rephi-Q\blphi)d\blphi. \label{first-R-formula} 
\eeqa
%which follows  from formula~(\ref{integral-formula}).
For reasons which will become clearer below, we refer to $\mcR$ as the renormalization map. In practice, we do not block average from $\bleta$ to $\reps$ in one step, but do it recursively in small steps, in order to keep the large field contributions under control. 
 %%%%%%%%%%%%%%%%%%%%%%%%%
 \subsection{Renormalization conditions}\label{Renormalization-conditions}
 %%%%%%%%%%%%%%%%%%%%%%%%%

\newcommand{\blde}{{\blue{\de}}}

 The effective potential $V^{\eff}_{\bleta}$ should describe the macroscopic behaviour of the system, like the classical macroscopic potential  $V^{\CL}_{\bleta}$. Thus we can try to fix the  parameters of $V^{\eff}_{\bleta}$  by comparing it with $V^{\CL}_{\bleta}$,
 in the spirit of Bohr correspondence.  One cannot require the two potentials to coincide exactly, since quantum corrections are inevitably present. Instead, we proceed as follows: 
Let $\blphi_{\mrm{min}}$ be one of the  minimizing configurations of $V^{\CL}_{\bleta}$. (For example, for $\phi^4$ theory we have $\blphi_{\mrm{min}}=0$). We then consider a finite-dimensional family of slowly varying perturbations
\beqa
{\blde}(\boldsymbol{t})=t_1 1+t_2x_\mu+\ldots
\eeqa
around $\blphi_{\mrm{min}}$. Such configurations represent the long-wavelength modes on which both the classical and the effective descriptions are expected to be valid. In other words, they are the big waves from Fig.~\ref{fig:waves}. The correspondence condition is imposed in the form
\beqa
V^{\eff}_{\bleta}\bigl(\blphi_{\mrm{min}}+{\blde}(\boldsymbol{t})\bigr)
\simeq
V^{\CL}_{\bleta}\bigl(\blphi_{\mrm{min}}+{\blde}(\boldsymbol{t})\bigr), \label{callibration}
\eeqa
where $\simeq$ means that the Taylor coefficients in $\boldsymbol{t}$ agree up to a prescribed finite order. These `renormalization conditions' determine the relevant parameters of the effective action and, through their relation to the microscopic theory, the parameters of the microscopic action. This formulation of renormalization conditions is inspired by \cite[Section~3.5]{Di13}. We refer there for the technical question if  $V^{\eff}_{\bleta}$, defined above on the background field, can be evaluated on  $\blphi_{\mrm{min}}+{\blde}(\boldsymbol{t})$.  For alternative non-perturbative prescriptions for fixing the renormalized parameters, see Bauerschmidt--Brydges--Slade \cite[Section~6.2]{BBS19}, Benfatto--Falco--Mastropietro \cite[Section~2.2]{BFM07}, and Duch \cite[Theorem~1.1(D) and Remark~1.3]{Du24}.

The following analogy with experimental physics may be useful:  the effective potential $V^{\eff}_{\bleta}$ is a more sensitive but initially uncalibrated measuring device. It is calibrated in  (\ref{callibration}) against the older, less sensitive classical description $V^{\CL}_{\bleta}$ on configurations for which both are expected to give reliable results.  This and the previous subsection should make it clear that the physical meaning of  `renormalization' is in  matching a microscopic theory to macroscopic data.

 Let us conclude this section with a historical remark: Bohr insisted that his correspondence principle is more than just the requirement of a correct semi-classical limit of a quantum theory \cite[Section~2]{BB25}.  Instead,  classical theory should give  concrete, technical input  for a formulation of a quantum theory.  This aspect was particularly important in old quantum mechanics, in the absence of a reliable mathematical apparatus. In  modern, non-relativistic quantum mechanics  Bohr correspondence is fully captured by canonical quantization and thus may appear to be superfluous. But it returns via the back door in QFT with  the need to fix the renormalization conditions, cf. (\ref{callibration}). Again, it is a technical ingredient of the construction, not just a consistency check. In QFT  Bohr correspondence is not automatized by the mathematical formalism but has to be imposed `by hand' like in old quantum 
 mechanics\footnote{These remarks may serve as an explanation of why QFT textbooks contain plenty of figures of `running coupling constants' while hardly any comparable figures appear in quantum mechanics textbooks.}. 
This suggests that we live in the era of `old QFT', cf. footnote~\ref{Haag-footnote}.

%%%%%%%%%%%%%%%%%%%%%%%%%%%%%%%%%
\subsection{How to quantize scalar fields?}\label{How-to-quantize-fields}
%%%%%%%%%%%%%%%%%%%%%%%%%%%%%%%%%
\newcommand{\nup}{P}

Only at this stage can the problem we wanted to solve, that is, to control the convergence of the partition function, be stated. 
We want to control  $Z_{\bleta}:=\int \e^{-\hbarr V^{\clbl}_{\bleta}} \dd\nup_{\bleta,\free}$ as $\bleta\to 0$, while 
\beqa
V^{\eff}_{\bleta}(\blphi_{\mrm{min}}+\blde(\boldsymbol{t}))\simeq V^{\CL}_{\bleta}(\blphi_{\mrm{min}}+\blde(\boldsymbol{t})) \label{Bohr-condition}
\eeqa
holds for suitably chosen configurations $\blde(\boldsymbol{t})$. Only now, after fixing (\ref{Bohr-condition}), can the
sequence $\{ Z_{\bleta} \}_{0<\bleta\leq  \reps }$ be defined.

Summing up, a tentative answer to the question `How to quantize scalar fields?' is the following:
%%%%%%%%%%%%%%%%%%%%%%%%%%%%%%%%%%%%%
\begin{enumerate}

\item[(a)] Choose   $V_{\bleta}^{\clbl}$.

\item[(b)] Block average  $\e^{-\hbarr V^{\eff}_{\bleta}(\blphi^0(Q\,\cdot\,)  ) }:=( \mcQ \e^{- \hbarr V^{\clbl}_{\bleta}})(\,\cdot\,)$. 

\item[(c)] Impose  $V^{\eff}_{\bleta}\simeq V^{\CL}_{\bleta}$.

\item[(d)] Control $\lim_{\bleta\to 0}  Z_{\bleta}$.  

\end{enumerate}
%%%%%%%%%%%%%%%%%%%%%%%%%%%%%%%%
Subsequently, the continuum limit of other relevant quantities, like the correlation functions, should be established.  This can be achieved by adding source terms  to the potential and differentiating the resulting normalized generating functional $Z_{\bleta}[J] / Z_{\bleta}[0] $ w.r.t. the source $J$ at $J=0$. Unlike $Z_{\bleta}$, this quotient is invariant under a constant shift in the potential, which amounts to the choice of additive constant in $V^{\CL}_{\bleta}$.  %terms $ \bleta^3\sum_{x\in \La_{\bleta}} \blphi(x)J(x)$ to %the potential  
  Although the above quantization procedure is certainly not new, it is not easy to find in the literature. We extracted it mainly from  \cite{Di13}, \cite[Section 4.2]{FFS92}. We refer to this latter reference for a discussion of different discretizations of observables \cite[Eq.~(15.14)]{FFS92}.

Let us point out an important limitation of the above version of the Bałaban framework:  It might happen that excitations of the macroscopic theory are bound states of the microscopic excitations. As such, they should be created from the vacuum by composite fields, i.e.,  complicated sums of products of microscopic fields $\blphi$.   However, the field  $\blphi^0(Q\,\cdot\,)$  (which is the argument of the macroscopic actions in (c) above) is a linear function of  $\blphi$ which does not encode any bound state structure. Thus, the above framework is not suitable to impose renormalization conditions reflecting physical properties of these bound states. 
%\st{It therefore appears too restrictive to describe %the emergence of glueballs,  which are bound states of %gluons, in Yang-Mills theories. So we have to generalize %this formalism.} 
In particular, it appears inconvenient to  describe the emergence of glueballs,  which are bound states of gluons, in Yang-Mills theories. So we are going to modify this formalism.

%%%%%%%%%%%%%%%%%%%%%%%%%%%%%%%
\subsection{How to quantize gauge fields?}\label{gauge-fields-section}
%%%%%%%%%%%%%%%%%%%%%%%%%%%%%%%
\newcommand{\bbZ}{ {\blue \bZ} }

In spite of the title of this subsection, we maintain here the scalar field notation for the sake of simplicity.  The difficulties related directly to local gauge invariance are well covered in the literature \cite{BJ85, GJ} and not our primary concern here. Instead, we want to focus on the 
problem that gauge fields lack a clean decomposition (\ref{splitting}) of the action into a free part and the interaction. 
 So we lack the probabilistic framework based on the free measure, which underlays the definition and interpretation of the map $\mcQ$.  But formula (\ref{first-R-formula}) suggests the following definition 
 of the effective action: 
\beqa
\e^{-\hbarr S^{\eff}_{\bleta}(\ti{\blphi}^0(\rephi))}:=\mcR(
\e^{-\hbarr S^{\clbl}_{\bleta}(\,\cdot\,)} )(\rephi)
:=\int \e^{-\hbarr S^{\clbl}_{\bleta}(\blphi)}  \de(\rephi-Q\blphi)d\blphi,   \label{new-effective}
 \eeqa
as a substitute for (\ref{cond-three}).

% \woj{Well, this is what the formula says. I feel that it would be pedagogically difficult to expand on  it here, since there is a much more urgent problem at this point: what is actually $\ti\blphi^{0}$? And this is what this paragraph is trying to answer.}

%\woj{Below (\ref{callibration}) I referred to Dimock for the question on which domain $V^{EFF}$ %is defined. Actually it is naturally defined on all microscopic fields (via the cluster expansion)
%and then restricted to the backrgound field $\phi^0$ (Formulas (238),(239) in Dimock1).}
The background field $\ti{\blphi}^0$ remains undefined at this stage, because definition (\ref{cond-two}) also relied on $\mcQ$. To specify this field, we first demand that 
$Q\ti{\blphi}^0(\rephi)=\rephi$ and rewrite (\ref{new-effective}) as follows
\beqa
\e^{-\hbarr S^{\eff}_{\bleta}(\ti{\blphi}^0(\rephi))}=\int  
  \e^{- \fr{1}{\hbar}\mcA^{\clbl}_{\bleta}( \ti{\blphi}^{0}(\rephi)+\bbZ  )}  \de(Q\bbZ ) \dd\bbZ,
  \label{steepest-descent}
  \eeqa
where we made a change of variables $\blphi=\ti{\blphi}^0(\rephi)+\bbZ$. Now the choice of $\ti{\blphi}^{0}(\rephi)$ is suggested by  semi-classical analysis: In the regime in which 
$\hbar$ is much smaller than the action  $\mcA_{\bleta}$, the steepest descent method says that the leading contribution to the integral (\ref{steepest-descent}) comes from the stationary point of $\mcA^{\clbl}_{\bleta}$. Keeping in mind the restriction given by 
$\de(Q\Cdot)$, we arrive at the following definition:
%%%%%%%%%%%%%%%%%%%%%%%%%%%%%%
\bed\label{BVP} (Bałaban variational problem \cite{Ba85,DST24}).  The background field  $\ti{\blphi}^{0}(\rephi)$ is a stationary point of  $\blphi\mapsto \mcA^{\clbl}_{\bleta}(\blphi)$ with the constraint $Q \blphi=\rephi$. 
\eed
%%%%%%%%%%%%%%%%%%%%%%%%%%%%%%%
As this choice of the background field  is suggested by semi-classical analysis, we see here again that  Bohr correspondence and Wilsonian block averaging belong together, as suggested in Subsections~\ref{Bohr-correspondence}, \ref{Renormalization-conditions}. 
In this context it is interesting to note that  in models with polynomial interactions, like those discussed in the previous section, we have two different choices of the background: $\blphi^0$  and $\ti{\blphi}^0$. 
Actually, it is easy to show that $\blphi^0$ is also a solution of the Bałaban variational problem, but for the \emph{free} action. Thus, from the point of view of 
semi-classical analysis, it is a less optimal background for the interacting model than $\ti{\blphi}^0$. While both may be legitimate from the point of view of renormalization theory,
$\ti{\blphi}^0$ may better describe the physical process of averaging of degrees of freedom. This is particularly plausible in the semi-classical regime, that is, at macroscopic scales. For this reason, in the case of Yang--Mills theories, the choice of an appropriate background field may be crucial for reaching the physical macroscopic theory of massive glueballs via the choice of a suitable renormalization group trajectory. Encouragingly,
 for an interacting system, a solution $\ti{\blphi}^0$ of the Bałaban variational problem is typically a complicated, non-linear function of the basic fields. So, unlike $\blphi^0$, the background 
 $\ti{\blphi}^0$ may encode the internal structure of glueballs. 
 The improved framework uses this latter background field and proceeds as follows: 
 %%%%%%%%%%%%%%%%%%%%%%%%%%%%%%%%%%%% 
% \st{So, unlike the setting of the previous subsection %based on $\blphi^0$, the improved framework which we %state below allows, in  principle, for formation of bound %states, like glueballs, in the process of block averaging:}
 
% \woj{I agree with 2) but I would prefer not to enter here into technical considerations.}
  
%%%%%%%
\begin{enumerate}

\item[(A)] Choose   $S^{\clbl}_{\bleta}$.

\item[(B)] Block average  
$\e^{-\hbarr S^{\eff}_{\bleta}(\ti{\blphi}^0(\rephi )  ) }:=( \mcR \e^{- \hbarr S^{\clbl}_{\bleta}})(\rephi)$. 

\item[(C)] Impose  $S^{\eff}_{\bleta}\simeq S^{\CL}_{\bleta}$.

\item[(D)] Control $\lim_{\bleta\to 0}  Z_{\bleta}$.  

\end{enumerate}
%%%%%%%%%%%%%%%%%%%%%%%%%%%%%%
Of course, subsequently, also the continuum limit of other relevant quantities should be established.

% \woj{I cannot agree here. First, Dimock just keeps $\reps$ fixed and so does Yoh, to my understanding, in the paper on the continuum limit of the partition function (The scale $L^{-{\Delta}}$ at which RG conditions are imposed, is fixed. The auxiliary scale $L^{-(N-k)}$, at which the partition functions from the two flows (starting at $L^{-N}$ and $L^{-(N+1)}$) are compared, goes to zero, i.e., there is a suitable dependence $k=k(N)$). Second, if in YM $\reps$ was supposed to go to zero, it could be difficult to get the units right in the theory of massive glueballs.  }

As mentioned in Subsection~\ref{Field-configurations-action}, we know the microscopic classical action $S^{\clbl}_{\bleta}$ for gauge theories thanks  to a lucky guess of Yang and Mills.
It is the familiar theory of massless gluons.
The weakest point in our understanding is point (C), especially the form of the  macroscopic classical action  $S^{\CL}_{\bleta}$,  which should describe massive glueballs. While the non-zero mass of the glueballs is not a problem in principle, due to the presence of the dimensionful parameter $\reps$, some a priori information about $S^{\CL}_{\bleta}$ appears to be necessary.  By comparing (B) and (C) one might think that $S^{\CL}_{\bleta}$ can simply be computed from $S^{\clbl}_{\bleta}$. 
We recall that  the logic is the opposite: We do not know a priori the coefficients of   
$S^{\clbl}_{\bleta}$ and  we want to compute them using $S^{\CL}_{\bleta}$ as input\footnote{For  readers familiar with the Polchinski flow equation approach the following analogy may be useful:  $S^{\CL}_{\bleta}$ plays the role of boundary conditions for the flow equation. 
In general, it is impossible to compute boundary conditions from an equation.}. 
In practice, imposing $S^{\eff}_{\bleta}\simeq S^{\CL}_{\bleta}$ in the presence of mass generation involves  a subtle interplay between both sides of the relation as we will see in  Section~\ref{mass-gap}.

If we were `only' interested in the  problem of constructing Yang-Mills theories in a box, we could choose  $S^{\CL}_{\bleta}$ of a similar functional form to $S^{\clbl}_{\bleta}$. Then a proper formulation of the relation $S^{\eff}_{\bleta}\simeq S^{\CL}_{\bleta}$ could be found    
by considerations similar to those in Subsection~\ref{Renormalization-conditions} and tested in perturbation theory. That would provide a convincing conjecture for the continuum limit of the partition function in Yang--Mills theories in finite volume. Such a conjecture would be a good starting point for deciphering  the famous series of papers of  Bałaban on the partition function of Yang-Mills theories in a box. However, in the next section we will try to do better than that and propose a variant of $S^{\eff}_{\bleta}\simeq S^{\CL}_{\bleta}$ suitable for theories with mass generation.

%%%%%%%%%%%%%%%%%%%
\section{Mass generation}\label{mass-gap}
%%%%%%%%%%%%%%%%%%%%
\setcounter{equation}{0}

The problem of mass generation in Yang--Mills theories is a Holy Grail of mathematical physics, yet at the same time the daily bread of particle physics, cf. \cite{MS82}, \cite[Sec.~2.2]{Ja15}.  As a natural first step towards a mathematical proof is to understand  physicists' heuristics, we try to incorporate these arguments here into our earlier discussion. We jump directly to Yang-Mills here leaving aside the huge literature on mass generation in simpler models. We particularly recommend the pioneering works of Coleman and Weinberg  \cite{CW73} as well as Gross and Neveu  \cite{GN74} as  complementary reading.

The microscopic classical action of Yang-Mills theory has the form   
\beqa
S_{\bleta}^{\clbl}=\bigg[\fr{1}{4g_{\bleta}^2} \int d^4x\, F^a_{\mu\nu} F^{a,\mu\nu}\bigg]_{\bleta}, \label{S-YM}
\eeqa
where the notation $[\ldots]_{\bleta}$ means the usual discretization of the expression in brackets on a microscopic $\bleta$-lattice.  Regarding $S^{\CL}_{\bleta}$, we  recall that its argument is not the microscopic field of the theory but a background field $\ti{\blphi}^0$ which should solve the Bałaban variational problem of Definition~\ref{BVP}. 
In order to determine $S^{\CL}_{\bleta}$, we impose, as a tentative condition the pointwise   equality of the traces of the 
(symmetric, gauge invariant, conformally improved) stress-energy tensors of the effective and classical theories
\beqa
%S^{\eff}_{\bleta}\simeq S^{\CL}_{\bleta}\quad \Leftrightarrow \quad   
(T^{\eff}_{\bleta})^{\mu}_{\phantom{4}\mu}= (T_{\bleta}^{\CL})^{\mu}_{\phantom{4}\mu}. 
\label{stress-tensor-equality}
\eeqa

We note in passing that the definition of the energy--momentum tensor in lattice QFT requires care. For a construction based on translation Ward identities and recovery of the trace anomaly in the continuum limit, we refer to \cite{CCMP90}. Regarding the trace-anomaly matching condition (\ref{stress-tensor-equality}), the motivation behind it  is the following \cite{MS82},\cite[Sec.~2.2]{Ja15}: From the point of view of classical field theory, the Yang-Mills action is scale invariant in the continuum. The corresponding Noether current has the form $D^{\mu}=x_{\nu}T^{\mu\nu}$. Hence, by translation invariance ($\partial_{\mu} T^{\mu\nu}=0$), we obtain $\pa_{\mu}D^{\mu}=T^{\mu}_{\phantom{4}\mu}=0$. Thus the current is classically conserved. However, quantum Yang-Mills theory is not scale invariant, particularly due to the running of the 
coupling constant.
% It quantifies its deviation from scale invariance, which is due to the running of the %coupling constant.  
The requirement~(\ref{stress-tensor-equality}) enforces a corresponding deviation from scale invariance of  $S^{\CL}_{\bleta}$, which may be due to a mass term. This is how condition~(\ref{stress-tensor-equality}) should enable mass generation.
Perturbation theory suggests that the trace of the stress-energy tensor is invariant under the flow of the renormalization group~\cite{Ni77}. From this perspective, condition~\eqref{stress-tensor-equality} is a natural matching condition between the microscopic and macroscopic scales.

% In the regime in which (\ref{effective-action-transitory}) is valid, this is only due to the %running of the coupling constant  
%$\reps\mapsto g(\reps)$.
Given  $S^{\CL}_{\bleta}$  we can  impose the renormalization condition by analogy with~(\ref{Bohr-condition})
\beqa
S^{\eff}_{\bleta}(\blphi_{\mrm{min}}+\blde(\boldsymbol{t}))\simeq S^{\CL}_{\bleta}(\blphi_{\mrm{min}}+\blde(\boldsymbol{t})), \label{Bohr-condition-GF}
\eeqa
for suitable perturbations around the minimum of  $S^{\CL}_{\bleta}$.   Using (\ref{Bohr-condition-GF}),
we can try to determine $g_{\bleta}$ by following backwards the renormalization group flow. Then the problem of the continuum limit $\lim_{\bleta\to 0} Z_{\bleta}$ (and for other quantities) can be studied as suggested in Subsection~\ref{gauge-fields-section}.

 Let us summarize the logic of the above discussion: We start from $S_{\bleta}^{\clbl}$, obtain $S^{\eff}_{\bleta}$ from (\ref{new-effective}) and compute the corresponding trace of the stress-energy tensor $(T_{\bleta}^{\eff})^{\mu}_{\phantom{4}\mu}$ following \cite{CCMP90}. 
We know the functional form of these quantities but not the values of the couplings. Next, we try to find the functional form of  $S^{\CL}_{\bleta}$ so that condition~(\ref{stress-tensor-equality}) holds. Referring to macroscopic experiments, we fix the couplings of $S^{\CL}_{\bleta}$. Using both relations (\ref{Bohr-condition-GF})  and (\ref{stress-tensor-equality})  we determine the couplings of  $S_{\bleta}^{\clbl}$ in terms of the parameters of $S^{\CL}_{\bleta}$ and compute the continuum limit of quantities of interest.  
 
One can ask if the trace anomaly matching condition (\ref{stress-tensor-equality}) is restrictive enough to guide us  towards  $S^{\CL}_{\bleta}$.
This turns out to be the case under certain simplifying assumptions:
% \woj{This is not really compatible with the condition $G^4\simeq cF^a_{\mu\nu} F^{a,\mu\nu},  c>0$, where we just introduce one scalar field $G$.}
Suppose $S^{\CL}_{\bleta}$ was a scalar field theory,  with some unspecified potential. Suppose it describes one glueball field $G$,   which is linked to the basic gauge field
by  $G^4\simeq cF^a_{\mu\nu} F^{a,\mu\nu},  c>0$. Then, by matching the trace anomalies of  gauge theory and this scalar field theory one obtains the usual action of the lightest glueball
\cite{MS82},\cite[Sec.~2.2]{Ja15}
%the trace anomaly matching allows to compute this potential.  This is the idea of %the standard derivation of the action of the lightest glueball 
\beqa
S^{\CL}_{\bleta}=\bigg[\int d^4x\, \bigg\{\h (\pa_{\mu} G)^2+\fr{1}{4} \fr{m_G^2}{\La^2} \bigg(\ln|G/\La|-\fr{1}{4}\bigg)G^4 \bigg\}\bigg]_{\bleta}, \label{glueball-Lagrangian-x}
\eeqa
where $m_{G}, \La>0$.  The potential above has minima at $\pm \La$ with massive quadratic fluctuations around them with mass $m_{G}$. To match this classical action to the l.h.s. of (\ref{Bohr-condition-GF}) we would have to compute the effective action from (\ref{new-effective}) for the  glueball field $G$, on which we will comment below.  In spite of all the simplifications,  action~(\ref{glueball-Lagrangian-x}) is useful for interpretation of experimental data on scalar mesons that are candidates for the lightest glueball  $J^{PC}=0^{++}$~\cite{JGR14}.   We also want to emphasize that the lightest glueball is by no means an ephemeral object: Its physical mass  is comparable to  the mass of the proton. So we are dealing with a robust physical excitation, not some formal curiosity!

We warn the reader that the physical glueball mass 
$m_{G,\mrm{ph}}$, defined by the exponential decay of correlations, may differ from the classical mass $m_G$ from (\ref{glueball-Lagrangian-x}) and should be independent of~$\reps$. In principle, thus defined  $m_{G,\mrm{ph}}$ could be imposed as a renormalization condition throughout all scales, instead of  (\ref{stress-tensor-equality}), (\ref{Bohr-condition-GF}). But this approach, familiar from computational lattice gauge theory~\cite{BCN82,Mi96}, does not give much insight into the underlying physical mechanisms. 

  It should be stressed that the scalar field theory ansatz for the classical action, which led to (\ref{glueball-Lagrangian-x}),  is an oversimplification. In a rigorous discussion, starting from (\ref{S-YM})-(\ref{Bohr-condition-GF}), $G$ could be a gauge-invariant collective variable constructed from the background field  $\ti{\blphi}^0$  solving the Bałaban variational problem. Its relation to the basic fields could thus be more complicated than $G^4\simeq cF^a_{\mu\nu} F^{a,\mu\nu}$ and the resulting classical action may not resemble (\ref{glueball-Lagrangian-x}).  Nevertheless, the overall logic leading to 
(\ref{glueball-Lagrangian-x}) may serve as a blueprint for quantization of QFT with mass generation.

  %%%%%%%%%%%%%%%

\vspace{0.5cm}  

%%%%%%%%%%%%%%%%%
\nin \textbf{Acknowledgements:}  Financial  support  
 of the National Science Centre, Poland, via the grant `Sonata Bis' 2019/34/E/ST1/00053,  is gratefully acknowledged.
%%%%%%%%%%%%%%%%%%%%

\vspace{0.5cm} 

%%%%%%%%%%%%%%%%%%%%
\nin \textbf{Statement on the use of AI:} ChatGPT was used occasionally to improve the precision of the discussion, assist with literature searches and edit the text.  It also created the figures.

\appendix

\end{document}